# STRATEGIC UAV TRAFFIC MANAGEMENT FOR INTER-OPERATOR SYSTEMS

Yan-Wei CHEN [a], Li-Hsing YEN [a] and K.I. WONG [b]

*[a] Department of Computer Science, National Yang Ming Chiao Tung University, Taiwan*
*Email: kuma.yanwei.cs12@nycu.edu.tw, lhyen@cs.nycu.edu.tw*

*[b] Department of Transportation and Logistics Management, National Yang Ming Chiao Tung University, Taiwan*
*Email: kiwong@nycu.edu.tw*

## ABSTRACT

The growing low-altitude economy makes unmanned aerial vehicle (UAV) operations pivotal to urban mobility, yet sharing airspace among competing operators poses a challenge to commercial privacy. While centralized strategic management ensures flight safety, a single cost model cannot satisfy operators' distinct commercial preferences. This study proposes a two-tier decentralized strategic management aligned with the FAA's concept of operations. Operators plan locally via a cooperative heuristic shaped by their own commercial preferences, while a service provider arbitrates cross-operator conflicts through a rule-based protocol without observing those preferences. In a city-scale simulation with three heterogeneous operators, no uniformly imposed weight profile under centralized management can satisfy all operators, whereas the decentralized one satisfies each. To our knowledge, this is among the first frameworks in which operators generate trajectories under their undisclosed commercial objectives while cross-operator conflicts are blindly arbitrated, thereby bridging engineering feasibility and commercial viability for future UAV traffic management.

## 1. INTRODUCTION

The low-altitude economy (LAE) has significantly boosted urban air mobility (UAM) and unmanned aerial vehicle (UAV) applications. Organizations, including the International Civil Aviation Organization (ICAO, 2020), the Federal Aviation Administration (FAA, 2022), and European Organisation for the Safety of Air Navigation (EUROCONTROL, 2023), promote unmanned aircraft system traffic management (UTM) that governs how UAVs manage and coordinate flights within shared airspace. Pre-flight strategic planning is the stage within UTM that resolves potential conflicts before takeoff. This stage is temporally decoupled from real-time tactical maneuver to balance airspace security and capacity (ICAO, 2020, FAA, 2022, EUROCONTROL, 2023). Strategic spatiotemporal planning improves the predictability of airspace resource allocation and eases the computational burden of tactical maneuver, which matters because commercial UAVs operate with limited battery capacity (Li et al., 2026, Chin, 2024, Li et al., 2022). Hence, the academic community has recognized the necessity of strategic planning (Li et al., 2026, Hamissi et al., 2024, Fremond et al., 2026, Chin, 2024, Tang and Xu, 2023, Li et al., 2022, Ho et al., 2022). Most of the recent literature in the strategic context, however, assumes a single operator who strategically plans trajectories and schedules for its own UAV flights. Only a smaller body of work explicitly considers the interaction among multiple competing operators (Yang et al., 2026, Liu et al., 2026, Tang et al., 2021, Papa et al., 2022, Li et al., 2022).

In complex airspace, it is particularly essential to manage operators' flight plans strategically. Most strategic management models rely on global centralized control (Yang et al., 2026, Tang et al., 2021, Zhu et al., 2026, Vitale et al., 2026, Chin, 2024, Li et al., 2022). Tang and Xu (2023) first proposed delay optimization for strategic conflict resolution, and Fremond et al. (2026) later integrated this approach into a broader U-space setup. Advanced frameworks for negotiation (Liu et al., 2026) still compute alternative takeoff times centrally. Under the centralized paradigm, operators must either cede their planning entirely to a shared computing instance or disclose the private preferences needed for planning. This centralized paradigm also risks failures due to poor scalability.

Protecting business secrets for coordination among competing operators is crucial to boosting the LAE. Much of the literature overlooks this need, and information sharing remains a critical hindrance (Pinto Neto et al., 2023). Suggested approaches to this coordination also diverge: European U-space regulations favor a centralized processing approach that grants significant control to the service provider (SP) in UTM (EUROCONTROL, 2023), whereas the FAA-advocated federated decentralization (FAA, 2022) better protects operators' autonomy and privacy. Existing multi-operator studies, however, do not closely follow these recommendations. Some studies treat operators directly as service providers (Ho et al., 2022), while others are not grounded in any standard (Li et al., 2022). Here, we accordingly adopt a standalone SP that coordinates operators' flights, resulting in a decentralized two-tier UTM architecture aligned with the FAA's suggestion. This study investigates whether a decentralized architecture can satisfy each operator's commercial preferences without disclosing them to the SP. Each operator retains full planning authority with respect to its own preferences, and the SP arbitrates cross-operator conflicts without knowledge of respective preferences. Such a mechanism would eliminate the need for disclosure without sacrificing the strategic-planning guarantees of a shared, central management.

The main contributions are as follows:

- Two-Tier Decentralized Framework for Heterogeneous Privacy: This framework protects operator privacy through operators' independent processing flows and the SP's rule-arbitration boundaries.
- Obstacle-aware Cooperative Heuristic Algorithm: The operator uses Priority-Based Search (PBS) with pruning to resolve intra-fleet conflicts and an obstacle-aware spatiotemporal A* algorithm to plan collision-free trajectories with an obstacle-driven field cost and an operator-preferred cost.
- City-Level Large-Scale Simulation: A simulation of 2,000 missions among three operators with distinct cost profiles shows that no centralized alternatives bring all operators close to a decentralized mechanism.

## 2. SYSTEM MODEL

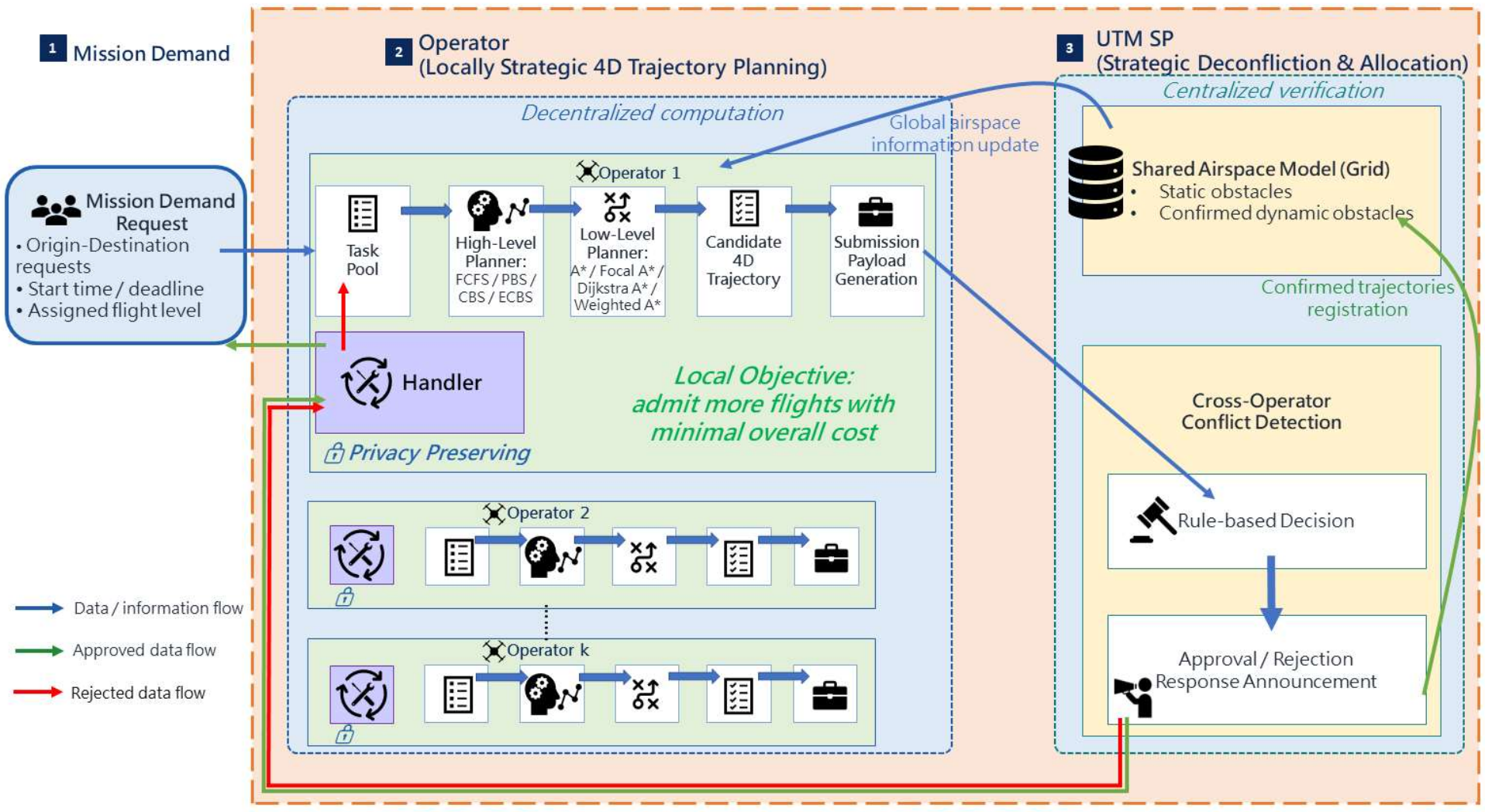

Figure 1. The Framework

This section introduces the proposed decentralized two-tier UTM architecture for strategic planning. The framework aligns with the FAA's principle of operator-controlled planning, under which planning computation remains with the operator rather than a centralized instance. Figure 1 illustrates the overall system framework and its flow. A strict privacy boundary divides the architecture into a global SP tier and a local operator tier. Operators retain full control over their private planning logic and do not disclose commercial preferences to the SP or competitors. This decentralized structure separates path planning from the centralized SP to ensure privacy protection and enhance scalability in large-scale multi-operator scenarios. The system comprises a set of independent commercial operators $\mathcal{O} = \{o_1, o_2, \ldots, o_m\}$. Each operator manages its own fleet and a corresponding mission set $\mathcal{T}_i$, and may hold distinct commercial preferences (e.g., minimizing detour distance or wait time). The individual operator computes four-dimensional (4D) collision-free flight plans for its task set locally. The planning for local flights is grid-based path optimization with weighted distance-versus-delay preference. Operators assign UAVs to execute single-flight missions with distinct origins, such as operator vertiports, and specific destination targets. These missions might be logistics, real-time data collection, or support for network connectivity. This strategic stage focuses exclusively on high-level planning. UAVs perform grid-based vertical takeoff and landing operations at the vertiports and maintain horizontal cruise between them at the designated flight level. The algorithm abstracts away continuous control and detailed aircraft dynamics. It delegates the physical execution of the generated grid paths to lower-level flight control.

The global SP occupies the top tier and acts as an independent arbitrator. This study assumes that a single SP manages multiple operators within one designated region. The SP detects spatiotemporal overlaps among operators without accessing their parameters and resolves cross-operator conflicts using a rule-based protocol based solely on trajectory information. It centrally grants flights and maintains overall airspace safety. This strategic coordination process eliminates the need for excessive cross-operator coordination or heavy real-time vehicle-to-vehicle communication (Chin, 2024).

## 2.1 Obstacle-aware Path Optimization in Spatial-temporal Grid Model

The flight environment constitutes a discrete 4D spatiotemporal state space $\mathcal{S}$. A specific state within this space is a coordinate tuple $s = (x, y, z, t) \in \mathcal{S}$. The vector $(x, y, z)$ represents the three-dimensional spatial grid position. The variable $t$ denotes the discrete time step. UAVs possess time-constrained 4D trajectories. They transition between states by moving in 6 adjacent spatial directions or hovering at their current grid points. Each transition advances the time index $t$ by one discrete step, which corresponds to one second of flight time. The path of grid visits incurs operational costs. Moreover, the environment also incorporates a discrete linear field cost around both static and dynamic obstacles. The discrete field assigns additional safety costs to legal states near the infeasible state set $\mathcal{S}_{obs} \subset \mathcal{S}$. This mechanism can deter UAVs from flying excessively close to hazards. The computation of the cost $c(d)$ is based on the distance $d$ to the nearest obstacle. The parameter $r_s$ defines the soft range of the field. The parameter $r_h$ is the hard range. This hard range strictly prohibits UAV entry. For any distance $d \leq r_s$, the cost function is expressed as:

$$c(d) = \lambda \cdot \max\left(0, 1 - \frac{d - r_h}{r_s - r_h}\right), \tag{1}$$

The parameter $\lambda$ scales the field cost. Every grid cell carries a baseline traversal cost of one unit. Hence, the total per-cell environmental cost equals $1 + c(d)$. The optimization minimizes these costs subject to obstacle constraints, so that UAVs autonomously reach the goal as short as they can and maintain a buffer distance from obstacles.

## 2.2 Multi-Operator Formulation and Two-tier Interaction

This subsection formalizes the multi-operator planning problem and specifies the detailed information exchanged across the privacy boundary. Each mission in an operator's mission set $\mathcal{T}_i$ originates from a request collected within a specific time window and specifies an origin, a destination, an exogenously assigned flight level, and a mission deadline. Each operator's local objective is to minimize the cost of its flights, drawn from both the obstacle-aware grid model and its own commercial preferences, while maximizing mission completion rate without spatiotemporal conflicts among its UAVs. The global system aims to maximize the total number of successful missions across all operators. This single-SP scope leaves multi-provider coordination outside this research. The simplification concerns only the number of arbitrating instances. Operators still perform all planning themselves, just as in the FAA's federated model, whether one SP or several coexist in the same region. Prior work has addressed multi-provider coordination (Ho et al., 2022, Tang and Xu, 2023).

Operators coordinate internally to resolve conflicts within their own fleets, then submit a finalized list of spatiotemporal trajectory requests $\Pi_i = \{\pi^{(i,k)} | k \in \mathcal{T}_i\}$ to the SP. Each trajectory $\pi^{(i,k)}$ consists solely of a sequence of 4D state coordinates $(x, y, z, t)$, for each operator $i \in \{1, \ldots, m\}$ and mission $k \in \mathcal{T}_i$. This minimal data schema is the only information that crosses the boundary: the SP acts strictly as a deterministic arbitrator, resolving conflicts and allocating airspace resources without participating in path optimization for individual operators. This structural decoupling isolates global strategic management from private business consideration.

The interaction operates on a rolling-horizon basis over discrete time epochs. At the beginning of each epoch, operators independently generate trajectories for their fleets and submit the resulting trajectory set $\Pi_i$ to the SP, which processes all incoming requests simultaneously as a single batch and resolves any spatiotemporal overlap within the batch based on arrival timestamps (i.e., the time at which the mission was originally collected). A trajectory that does not conflict with any previously approved plan or other request in the same batch receives approval. Otherwise, the SP rejects it and returns updated airspace information for the operator to replan locally. The operator resubmits the revised trajectory within the same epoch, and this cycle repeats until approval. If the low-level planner cannot find a feasible alternative within the current epoch (e.g., due to severe congestion), the task is deferred to the next epoch, and this rolling deferral repeats until the task's departure time exceeds the deadline. Approved trajectories become dynamic obstacles for subsequent planning. This avoids later requests altering established results and keeps the system stable at the strategic stage. The iterative handshake ensures global safety without requiring direct cross-operator communication.

## 3. PROPOSED METHOD

Two algorithmic components play critical roles in the architecture proposed in Section 2.

### 3.1 Cooperative Heuristic Intra-Operator Planning

Each operator fully resolves conflicts among UAVs within the same operator prior to handshake submission, and the primary objective of each UAV is to reach the service destination grid before the mission deadline. The cooperative heuristic consists of a high-level fleet coordinator and a low-level path planner. The high-level coordinator utilizes Priority-Based Search (PBS) (Ma et al., 2019) to manage intra-fleet interactions. The coordinator dynamically constructs a priority tree to represent the search order of UAVs, rather than performing joint state-space optimization. When the coordinator detects an intra-fleet conflict, it assigns a priority constraint between the conflicting UAVs. This constraint forces the lower-priority UAV to treat the higher-priority flights as obstacles. The low-level path planner computes grid-based 4D trajectories under the established priority constraints set by PBS. The planner implements a spatiotemporal A* algorithm that expands 4D states in order of the total cost $f(s') = g(s') + h(s')$, where $g(s')$ denotes the accumulated cost from the start state and $h(s')$ is a heuristic search estimation of the remaining distance from the current grid position $(x', y', z')$ to the destination $(x_g, y_g, z_g)$. The transition cost from a state $s$ to a neighboring state $s'$ combines three terms:

$$C(s, s') = (1 + c(d(s'))) + c_{pend}(s') + c_{op}(s, s'), \tag{2}$$

The first term reuses the field cost $c(d(s'))$ defined in Eq. (1), where $d(s')$ denotes the distance from $s'$ to the nearest static obstacle or dynamic obstacle. The second term, $c_{pend}(s')$, applies the same field formulation to the operator's own pending intra-fleet trajectories. This term provides a safety buffer for UAVs that the SP has not yet finalized in the current batch. The third term, $c_{op}(s, s')$, captures each operator's commercial preference. It equals a wait cost weight $w_{wait}$ when the UAV hovers in place, and otherwise equals a distance cost weight $w_{dist} \parallel s' - s \parallel_2$ that scales with the physical distance traveled. Operators configure $w_{dist}$ and $w_{wait}$ independently. The same cost structure expresses each operator's distinct preference for detouring versus waiting.

The planner enforces a vertical takeoff and landing search estimation to meet terminal operations, since UAVs must perform vertical maneuvers at the origin and destination vertiports. This estimation is denoted as $h(s') = (1 + w_{dist}) \cdot D(s')$. $D(s') = | x' - x_g | + | y' - y_g | + h_z(s')$, where $h_z(s')$ equals the direct vertical distance $| z' - z_g |$ once the UAV reaches the destination's horizontal position.

Otherwise, $h_z(s')$ equals $| z_{i,k}^{FL} - z' | + | z_{i,k}^{FL} - z_g |$ to account for the mandatory climb to cruising altitude $z_{i,k}^{FL}$ followed by the descent to the goal. Since $D(s')$ never overestimates the true remaining travel time under the movement model defined in Section 2.1, the planner prunes any candidate state $s' = (x', y', z', t')$ whenever $t' + D(s')$ exceeds the mission deadline. This pruning limits the search space and keeps path generation fast. Moreover, scaling the heuristic estimation by $(1 + w_{dist})$ preserves the admissibility with respect to $g(s')$, since every movement transition costs at least $1 + w_{dist}$. Hence, the search returns a cost-optimal path regardless of each operator's weight configuration.

## 3.2 Rule-Based Inter-Operator Arbitration for Service Provider

The global SP resolves cross-operator trajectory conflicts through a deterministic arbitration mechanism. This study implements a rule-based First-Come-First-Served (FCFS) protocol at the SP tier. The primary objective of this rule-based approach is to establish a baseline for evaluating the architectural benefits of the decentralized framework. This deterministic mechanism avoids the computationally and logically complex schemes. The SP processes the incoming trajectory requests based on their originally collected timestamps without knowledge of the operator-specific commercial preferences that shaped each trajectory. When multiple operators submit conflicting trajectory requests within the same epoch, the SP grants the spatiotemporal right-of-way to the earliest request and treats it as a dynamic obstacle for subsequent requests in the remaining phase. Subsequent conflicting requests from other operators are rejected. The SP then follows the handshake protocol described in Section 2.2. This arbitration still guarantees absolute flight safety across operators at the SP server. Moreover, since each submitted trajectory already reflects the operator's own commercial preferences, the SP's ignorance of the underlying weights does not prevent those preferences from being honored in the final approved path. Thus, it can accommodate arbitrarily heterogeneous preference profiles in the decentralized framework.

# 4. EXPERIMENTAL RESULTS

## 4.1 Simulation Configuration

We evaluate the proposed framework using a simulation of a 100 $km^2$ region centered on Taichung City, Taiwan, based on OpenStreetMap building data. The airspace spans a discrete grid with 10-meter resolution and four cruising flight levels at 30, 60, 90, and 120 meters. Each grid transition corresponds to one second of flight time, defined in Section 2.1, so a UAV cruises at approximately 36 km/h. Mission origins and destinations follow building-density and population-activity patterns (Li et al., 2022). Mission distances follow a gamma-shaped trip distance distribution over the 1 km to 10 km range. Each mission's assigned flight level is drawn uniformly from the set of levels directly reachable by vertical ascent from its origin and destination. The scenario comprises 2,000 UAV missions distributed among three operators. The system operates in a rolling horizon of 15-minute epochs. Each operator follows one of three preference profiles, denoted Type1, Type2, and Type3, which differ in their distance weight $w_{dist}$ and wait weight $w_{wait}$ to represent distinct and extreme preferences. Type1 sets $w_{dist} = 1.0$ and $w_{wait}$=0.1 (i.e., preferring hovering but not detours). Type2 sets $w_{dist} = 0.5$ and $w_{wait}$=1.0 as an intermediate profile. Type3 sets $w_{dist} = 0.1$ and $w_{wait}$=8.0 (i.e., preferring detours but not hovering).

We compare the proposed decentralized framework, in which each operator plans based on its own profile, against three centralized alternatives. Each centralized mechanism applies a single uniform profile, either Type1, Type2, or Type3, across all three operators regardless of their actual preferences.

## 4.2 Evaluation Metrics

We evaluate the resulting trajectories using two categories of metrics: the detour distance, defined as the difference between the actual path length and the ideal unobstructed path length, and the wait time, defined as the number of hovering transitions. For satisfaction, we define each mission's extra cost as $w_{dist} \cdot (\text{detour distance}) + w_{wait} \cdot (\text{wait time})$, which matches the commercial-preference term $c_{op}(s, s')$ in Eq. (2). Each operator's average extra cost, denoted $\bar{c}_i$, is the mean of this quantity across all its missions, always evaluated using the operator's own true weights instead of weights used to plan the path. We assess cross-operator difference using Jain's fairness index (JFI) (Jain et al., 1984),

$$J(x_1, \ldots, x_n) = \frac{\left(\sum_{i=1}^{n} x_i\right)^2}{n \sum_{i=1}^{n} x_i^2}, \tag{3}$$

which ranges from $1/n$, indicating that the quantity is concentrated entirely on one operator, to 1, indicating perfect equality across operators. The cross-scenario satisfaction takes as input each operator's Operator Satisfaction Ratio (OSR), denoted as $OSR_i = \bar{c}_i^{d} / \bar{c}_i^{c,type}$. $\bar{c}_i^{d}$ is operator i's average extra cost under the decentralized mechanism and $\bar{c}_i^{c,type}$ is the same operator's average cost under the evaluated centralized scenario. The JFI of OSR measures whether a mechanism brings all operators close to the decentralized mechanism's outcome. Because the decentralized mechanism is evaluated against itself, its OSR equals 1 by definition and is shown as a reference line rather than a measured value.

## 4.3 Operator Satisfaction under Heterogeneous Cost Preferences

Figure 2 (a) reports the cross-scenario OSR and JFI of OSR for the three centralized alternatives. All three centralized types fall well below this reference, with JFI ranging from 0.690 to 0.833. Under the Type1 scenario, the least satisfied operator, Op_3, achieves only 2.1% of the decentralized result. Although the Type2 and Type3 scenarios report higher JFI values, this aggregate measure conceals comparable harm at the individual level. Under both types, Op_1 is the least satisfied operator, reaching only 15.4% and 11.6% in the decentralized case, respectively. Because each centralized type applies a single cost profile uniformly, it cannot reflect every operator's actual preferences, and the operator whose profile differs most from the imposed uniform weight suffers the greatest loss of satisfaction. Conversely, the decentralized mechanism avoids this loss since each operator always plans based on its own profile.

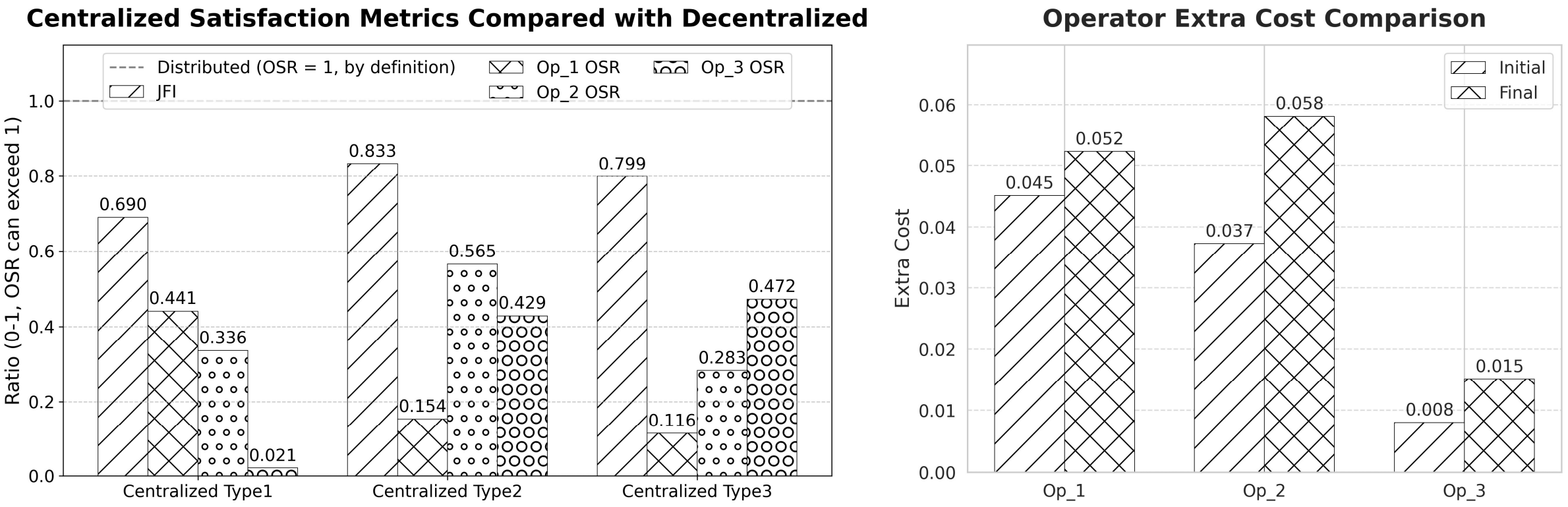

Figure 2 (a). Cross-scenario Metrics and Figure 2 (b). Decentralized Extra Cost Variation

## 4.4 Impact of SP-Level Arbitration and Operator Preference

Figure 2 (b) reports how SP-level cross-operator arbitration revises each operator's extra cost. It compares the cost before arbitration (Initial) with the cost after arbitration (Final). All three operators' costs rise after SP-level conflict resolution: Op_1 increases by 15.9%, Op_2 by 56.0%, and Op_3 by 88.9%. Each operator computes its Initial trajectory without knowledge of the other operators' claims on the same airspace. Once the SP rejects a conflicting request, the operator must replan with the confirmed trajectories of operators, and the resulting detour or wait raises the realized cost beyond what was originally anticipated. This shared increase reflects the cost of cross-operator coordination itself. Op_3's absolute cost after arbitration still remains less than one-third of Op_1's and Op_2's.

The delay and detour patterns follow each operator's preference profile: the Type1 alternative, which uniformly imposes the lowest wait weight, produces the highest total delay count among the three centralized alternatives across 64 missions, while the Type3, which imposes the highest wait weight, produces none. Under the decentralized mechanism, Op_3 records zero delayed missions even after SP-level arbitration, indicating that its wait-averse preference persists through replanning without the SP ever observing the underlying weight. Figure 3 and Table 1 report the full distributions.

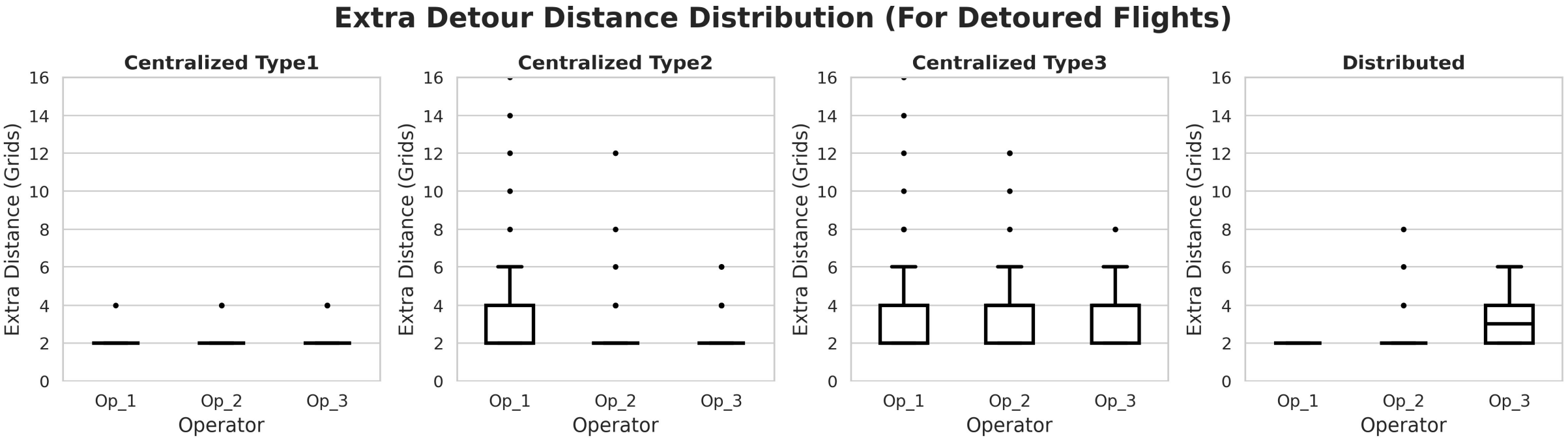

Figure 3. Detour Distance Distribution Across Scenarios

Table 1. Summary of Delayed Missions by Operator (Centralized Type1 and Decentralized)

| Scenario | Operator | Delayed / Completed | Delayed (%) | Mean (Max) Delay (steps) |
| --- | --- | --- | --- | --- |
| Centralized Type1 | Op_1 | 17/654 | 2.60 | 3.29 (14) |
| | Op_2 | 26/671 | 3.87 | 3.12 (14) |
| | Op_3 | 21/675 | 3.11 | 2.81 (8) |
| Decentralized | Op_1 | 11/654 | 1.68 | 2.00 (3) |
| | Op_2 | 2/671 | 0.30 | 1.00 (1) |
| | Op_3 | 0/675 | 0.00 | n/a |

Note: Under Centralized Type2, exactly one mission was delayed for each operator (1-step delay, 0.15% of completed missions). Under Centralized Type3, no missions were delayed for any operator.

## 5. CONCLUSIONS AND FUTURE WORK

In summary, the index results show that the centralized alternatives fail on both dimensions. No single uniform weight setting brings all three operators close to their individual satisfaction, and the resulting cost distribution is less balanced than that achieved by the decentralized mechanism. The proposed architecture demonstrates that decentralized strategic planning can protect each operator's commercial privacy while still accommodating heterogeneous cost preferences. Operators retain full control over the planning, and the SP arbitrates cross-operator conflicts without ever observing the weights.

The current arbitration rule treats every request as equally important upon arrival. FCFS ordering resolves conflicts predictably and keeps the service provider's role simple, but it does not distinguish a mission that carries substantial economic preferences or operational value from one that does not. Two missions competing for the same airspace at the same time therefore receive identical treatment regardless of their relative importance to the requesting operator or to the broader system. Future work will examine how the arbitration mechanism can incorporate each mission's underlying value and preferences into its resolution process, so that conflicts are resolved not only by who arrived first but also by what is at stake for the operators involved. Two further directions include investigating AI-driven methods for arbitration and planning, as well as testing the framework under spatially concentrated demand, such as in hotspots or during peak-hour congestion.

## 6. ACKNOWLEDGEMENTS

This work was supported by the National Science and Technology Council of Taiwan under grant numbers NSTC 115-2221-E-A49-102-MY2.